%% file: main.tex
\documentclass[10pt,conference]{IEEEtran}

\usepackage{amsmath}
\usepackage{amssymb}
\usepackage{graphicx}
\usepackage{subcaption}
\usepackage{algorithmicx}
\usepackage{algpseudocode}
\usepackage{algorithm}
\usepackage{algpseudocode}

\usepackage{booktabs}
\usepackage{threeparttable}
\usepackage{multirow}
\usepackage{tabularx}
\usepackage{array}
\usepackage{svg}
\usepackage[table]{xcolor}
\usepackage[numbers,sort&compress]{natbib}
\usepackage{pdflscape}
\usepackage{xurl}
\usepackage[hidelinks]{hyperref}
\usepackage{booktabs}
\usepackage{multirow}
\usepackage{pifont}

\usepackage{booktabs}
\usepackage{tikz}
\usepackage{pgfplots}
\usepgfplotslibrary{groupplots,statistics}
\usetikzlibrary{calc}
\pgfplotsset{compat=1.18}

\usepackage{xcolor}
\usepackage{listings}

\definecolor{contractbg}{RGB}{245,246,248}

\lstdefinestyle{contractjson}{
  basicstyle=\ttfamily\scriptsize,
  backgroundcolor=\color{contractbg},
  columns=fullflexible,
  keepspaces=true,
  breaklines=true,
  showstringspaces=false,
  numbers=none,
  frame=single,
  framerule=0pt,
  framesep=3pt,
  xleftmargin=3pt,
  xrightmargin=3pt,
  aboveskip=4pt,
  belowskip=4pt
}
\begin{document}

\title{DeRTL: Decoupling Design Reasoning from Implementation for Agentic RTL Generation}

\author{\IEEEauthorblockN{Yan Tan, Xiangchen Meng, Zijun Jiang and Yangdi Lyu$^{\dagger}$}
\IEEEauthorblockA{Microelectronics Thrust, The Hong Kong University of Science and Technology (Guangzhou) \\
$^{\dagger}$Corresponding author: yangdilyu@hkust-gz.edu.cn}
}

\maketitle

\begin{abstract}
Generating multi-module RTL designs with large language models requires consistent behavior across module boundaries. Existing LLM-based flows entangle specification reasoning with RTL implementation in a single generation step, and integration failures that propagate across modules obscure their root causes. We present DeRTL, an agentic framework that decouples design reasoning from RTL implementation through three contracts. From the natural-language specification, DeRTL derives structural, protocol, and functional contracts that make module interfaces, interaction timing, and functional behavior explicit and give each module a focused generation context. After multi-IR static linting, the validated contracts are compiled into an executable intermediate representation (IR) that serves as a reference model: satisfiability modulo theories-based bounded reachability analysis on the IR generates tests under protocol constraints, and RTL outputs are compared against the IR cycle by cycle. When an integration failure occurs, DeRTL replays each instance's recorded inputs to localize the fault to module logic or instance connections before repair. On ChipVerilog tasks with three or more modules, DeRTL achieves 52.94\%--58.82\% pass@5 across three LLMs, compared with 0\% for direct generation.
\end{abstract}


\input{intro}

\input{relatedwork}

\input{method}

\input{expriments}

\section{Conclusion}
\label{sec:conclusion}

DeRTL decouples design reasoning from RTL implementation by recording module interfaces, protocol timing, and functional behavior in linked contracts before coding. It validates these contracts via multi-IR static linting, compiles them into an executable IR to generate protocol-constrained tests, and gates dynamic simulation with pre-simulation static checks. When simulated RTL and IR outputs differ, DeRTL traces dependencies and replays recorded inputs at child instance boundaries to guide fault localization and single-attempt repair. Across evaluations, DeRTL raises pass@5 from 0\% with direct generation to 52.94\%--58.82\% across three LLMs on the 17 ChipVerilog tasks with three or more modules, achieves the highest pass@1 across all four CVDP categories (up to 96.40\% on spec-to-RTL), and passes 19 of 24 CVDP Heavy tasks. On AES and FPU, DeRTL is the only evaluated system to pass all modules while using substantially fewer tokens and repairs than MAGE or ROME, and its FPU implementation achieves the smallest post-synthesis cell area and highest estimated frequency (184.19~MHz). Although multi-IR static linting catches structural, protocol, and cross-contract inconsistencies before coding, semantic errors shared by the RTL and the contract IR can still escape detection. Independent semantic validation of the contracts against the specification is therefore an important direction for future work.

\bibliographystyle{IEEEtran}
\bibliography{references}

\end{document}

%% file: intro.tex
\section{Introduction}
\label{sec:introduction}

Large language models (LLMs) have shown strong potential for register-transfer-level (RTL) code generation~\cite{Benchmark_RTL_2022,VerilogEval}. On widely used benchmarks such as VerilogEval~\cite{VerilogEval} and RTLLM~\cite{lu2024rtllm}, recent methods achieve high functional correctness on single-module tasks~\cite{AutoChip,zhuqimeng,2024origen,liu2026verisure,11420300}. However, practical RTL designs are organized as hierarchies of interacting, reusable modules built on large codebases, and extending LLM-based generation from isolated modules to such designs remains challenging~\cite{chipverilog,du2026trace2skill,jin2025realbench}.

Prior work mitigates this difficulty through hierarchical decomposition. ROME~\cite{nakkab2024rome} uses hierarchical prompts to split a design into submodules, and HiVeGen~\cite{tang2025hivegen} further adds code reuse to reduce repeated generation. These methods reduce the size of each generation step, but behavioral and interface dependencies between modules remain a core challenge in multi-module RTL generation.

There are three key challenges in multi-module RTL generation. First, the generation context of a module is lengthy and poorly organized. For each target module, the context must include its specification, the behavior of its dependencies, and their interface constraints. When this information is scattered, the LLM may suffer from attention dilution, overlook constraints, and hallucinate. Second, design reasoning and RTL coding are coupled: in a single generation step, the model must understand the specification, derive cycle-by-cycle behavior, and implement that behavior in correct RTL. Third, verification cannot link an integration failure to the module that caused it. Correct individual modules do not ensure correct module interactions or protocol consistency. Modules that pass their own tests may still fail after integration because of incorrect connections, misaligned data and control signals, or incorrect state updates during stalls. Such errors propagate across modules and clock cycles before they appear at a top-level output, so the module where a failure appears is often not where it originates. HWE-Bench~\cite{cui2026hwe} reports cases where agents modify the module in which a failure appears but miss its upstream source. Effective feedback must therefore link each integration failure to the behavior of individual modules.

\begin{figure*}[t]
    \centering
    \includegraphics[width=1\linewidth]{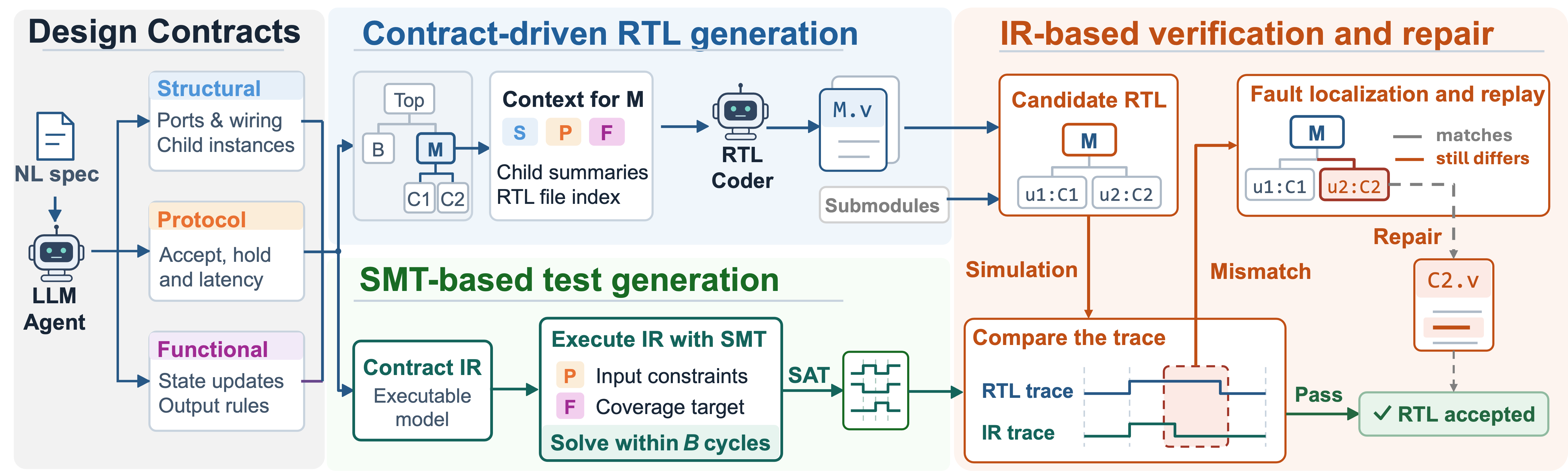}
    \caption{Overview of DeRTL: contract-driven RTL generation, SMT-based test generation, and hierarchical verification and repair. Dashed arrows denote the repair and re-verification path before acceptance.}
    \label{fig:overview}
\end{figure*}

We propose DeRTL, a contract-driven agent for multi-module RTL generation and verification. The key idea is to decouple design reasoning from RTL coding. To address the first two challenges, DeRTL derives three types of executable contracts from natural-language specifications. Structural contracts define module interfaces and instantiation connections, protocol contracts specify interaction timing and control constraints, and functional contracts define computational logic and state-update rules. These contracts make design decisions explicit before coding and provide focused context for each module. Before coding and IR compilation, a Python-based multi-IR static linter validates each contract and their cross-contract consistency with at most one revision attempt. For the third challenge, DeRTL combines a pre-simulation static lint gate (with at most one static repair attempt) with contract-based behavior checks, dependency tracing, and instance replay. DeRTL extracts coverage targets from the functional contract and applies satisfiability modulo theories (SMT)-based bounded reachability analysis under protocol constraints to produce test sequences that reach those targets. Each test sequence drives both RTL simulation and contract execution, and DeRTL compares their output traces. When outputs differ, DeRTL recursively traces output dependencies and replays inputs at child module boundaries to locate errors in module logic or connections. After confirming fault ownership, DeRTL makes at most one behavioral repair attempt per candidate and reruns the failing and regression tests. On the ChipVerilog tasks with three or more modules, DeRTL achieves 52.94\%--58.82\% pass@5 after repair across three LLMs, compared with 0\% for the baseline. Our main contributions are summarized as follows:

\begin{itemize}
    \item We introduce linked structural, protocol, and functional contracts that decouple design reasoning from RTL coding and improve generation correctness.
    \item We develop multi-IR static linting, SMT-guided test generation, and executable contract checks to catch structural and cross-contract defects early, validate RTL behavior, and improve multi-module repair efficiency by localizing failure sources.
    \item Experiments demonstrate substantial improvements in RTL generation correctness, raising pass@5 from 0\% to 52.94\%--58.82\% on ChipVerilog tasks with three or more modules across three LLMs.
\end{itemize}

%% file: relatedwork.tex
\section{Related Work}

Existing work improves RTL generation through model training, verification feedback, and structured generation workflows. Early efforts focused on improving generation quality through domain-specific pre-training and fine-tuning on Verilog corpora~\cite{thakur2024verigen, nijkamp2022codegen}. Feedback-driven methods were proposed to improve functional correctness by iteratively refining generated code using compiler diagnostics and simulation results~\cite{11420300,2024origen}. Multi-agent frameworks further advanced this line of research by assigning generation, verification, and debugging to specialized agents~\cite{mage}. Recent work also introduces hierarchical IRs to guide RTL and testbench generation~\cite{yin2026llm}. These approaches have been primarily validated on small, single-module benchmarks. Benchmarks such as VerilogEval~\cite{VerilogEval} and OpenLLM-RTL~\cite{OpenLLM} established standardized tasks and datasets for evaluating single-module Verilog generation. 

Generating complex multi-module designs requires not only single-module functional correctness but also correct module connections and coordinated control and data behavior. CVDP introduces more demanding design and verification tasks~\cite{cvdp}. RealBench~\cite{jin2025realbench}  and ChipVerilog~\cite{chipverilog}  evaluate LLMs on real-world intellectual property (IP) cores and hierarchical designs, revealing substantial performance gaps compared to single-module benchmarks. Existing methods organize multi-module generation through hierarchical decomposition, module reuse, and dependency graphs~\cite{nakkab2024rome,tang2025hivegen}. These methods shrink each generation step, but the behavioral and interface dependencies that connect modules are not made explicit. 

%% file: method.tex
\section{Methodology}
\label{sec:methodology}

\subsection{Overview}

DeRTL decouples design reasoning from RTL implementation and connects the two through linked contracts. As shown in Fig.~\ref{fig:overview}, its workflow has three stages: contract-driven RTL generation, SMT-based test generation, and IR-based verification and repair, guarded by multi-IR static linting (Fig.~\ref{fig:verification}). Three links hold the stages together. First, shared identifiers link the structural, protocol, and functional contracts of each module; before coding, multi-IR static linting validates these contracts (with at most one shared revision) so that the frozen contracts and child summaries form a focused generation context. Second, the validated contracts are compiled into a contract IR, which generates tests and provides the reference behavior against which the RTL is checked. Third, candidate RTL first passes a pre-simulation static lint check (with at most one static repair); when simulated RTL and IR outputs still differ, dependency tracing and instance replay attribute the mismatch to the logic or the instance connection of a specific module. With the contracts held fixed, DeRTL makes at most one behavioral repair attempt per candidate RTL design and reruns the failing tests.

\subsection{Contract-Driven RTL Generation}
\label{sec:rtl-generation}

To make design decisions explicit before coding, DeRTL derives three linked contracts for each module $M$ from the natural-language specification: a structural contract $S_M$, a protocol contract $P_M$, and a functional contract $F_M$. Each contract pairs natural-language descriptions with precise rules, defines every computation exactly once, and refers to the other two through shared module, port, and event identifiers.

\begin{figure}[h]
    \centering
    \includegraphics[width=1\linewidth]{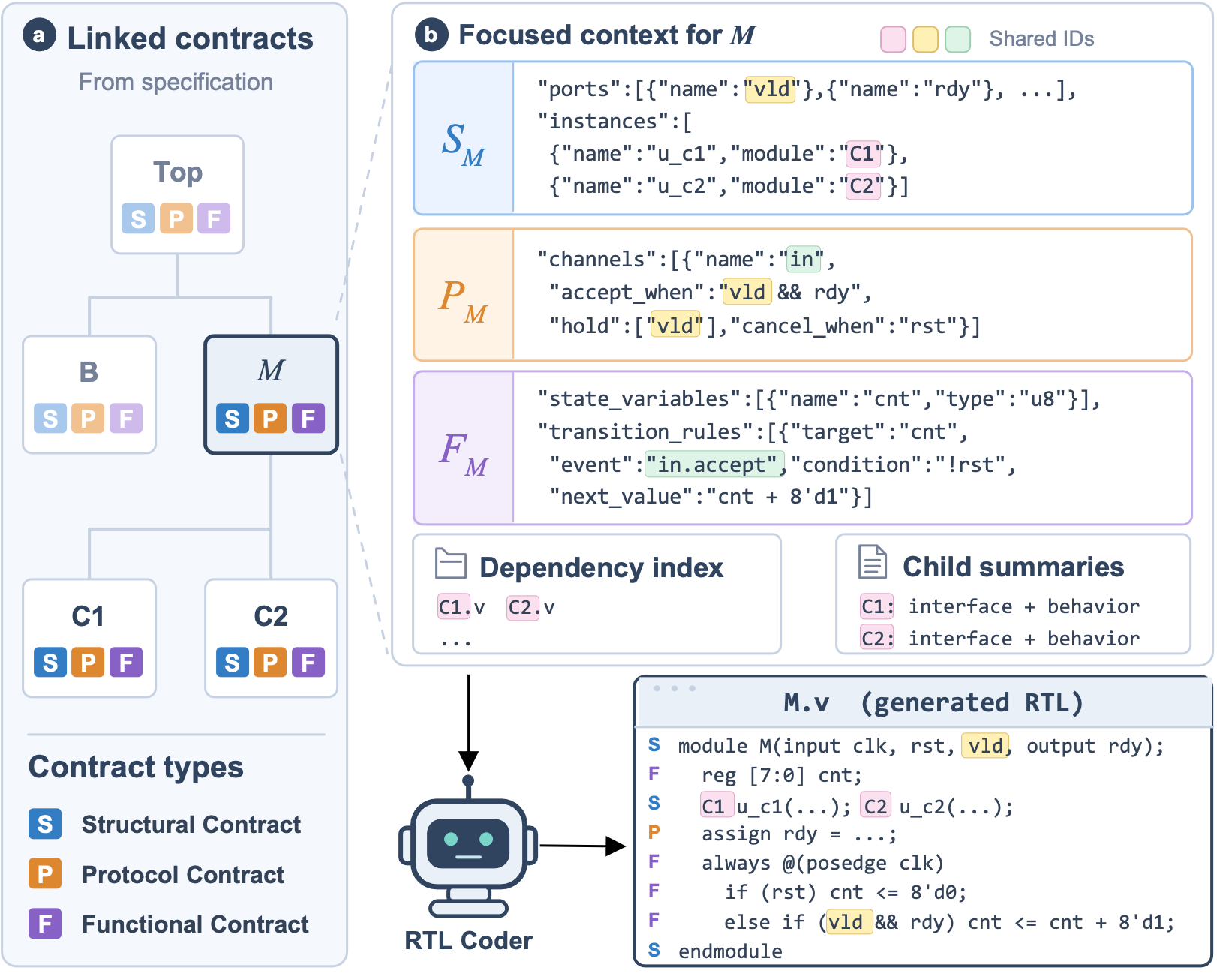}
    \caption{Linked design contracts and focused generation context for a target module.}
    \label{fig:rtl_generation}
\end{figure}

DeRTL generates child modules before their parents, so that each parent is implemented against concrete child interfaces. As shown in Fig.~\ref{fig:rtl_generation}, the generation context of a target module consists of its three validated contracts, summaries of its direct child modules, and a dependency file index; the agent retrieves further details on demand. This context states the module's local behavior and its dependencies explicitly, so the RTL coder implements rules that are already fixed instead of deriving them from the specification.

\paragraph{Structural contract}
The structural contract $S_M$ defines ports, parameterized types, child instances, and static connections. These rules guide RTL declarations, instantiation, and wiring.

\begin{lstlisting}[style=contractjson,caption={Format for Structural Contract}]
  "module": "name", "description": "hardware role",
  "parameters": {},
  "ports": [{
    "name": "port", "direction": "input/output",
    "type": "width, signedness, dimensions"}],
  "nets": [{"name": "net", "type": "type"}],
  "instances": [{"name": "instance",
    "module": "module type", "parameters": {}}],
  "connections": [{"consumer": "endpoint",
    "expression": "expression"}]
\end{lstlisting}

\paragraph{Protocol contract}
The protocol contract $P_M$ specifies input acceptance, signal stability, cancellation conditions, and request--response ordering and latency. DeRTL encodes external input obligations as constraints for SMT-based test generation.

\begin{lstlisting}[style=contractjson,caption={Format for Protocol Contract}]
  "module": "name",
  "sampling": {"clock": "clock", "edge": "edge"},
  "channels": [{
    "name": "channel", "accept_when": "condition",
    "payload": [], "hold": ["fields to hold"],
    "cancel_when": "reset or flush condition"}],
  "transactions": [{"request": "channel",
    "response": "channel", "ordering": "match order",
    "latency": "cycle range"}],
  "obligations": [{
    "description": "rule", "owner": "environment/design",
    "event": "sample event", "trigger": "condition",
    "capture": {}, "check": "predicate",
    "after_cycles": "delay", "cancel_when": "condition"}]
\end{lstlisting}

\paragraph{Functional contract}
The functional contract $F_M$ defines computational logic, selection, state updates, and output behaviors while referencing structural types and protocol events. It specifies operation order, bit widths, signedness, and result handling before RTL coding. DeRTL uses these rules to guide RTL generation and form the basis for test generation and verification.

\begin{lstlisting}[style=contractjson,caption={Format for Functional Contract}]
  "module": "name", "description": "goal",
  "algorithm": "computation",
  "combinational_rules": [{"target": "result",
    "expression": "expression"}],
  "state_variables": [{"name": "state", "type": "type",
    "initial": "value or unspecified"}],
  "reset_rules": [{"target": "state",
    "event": "reset event", "value": "reset value"}],
  "transition_rules": [{"target": "state",
    "event": "protocol event", "condition": "condition",
    "next_value": "expression",
    "priority": "update priority"}],
  "output_rules": [{"target": "output",
    "expression": "expression"}]
\end{lstlisting}

\subsection{Multi-IR Static Linting}
\label{sec:multi-ir-lint}

LLM-derived contracts may still contain structural omissions, bit-width mismatches, ill-formed protocol constraints, or inconsistent identifiers across $S_M$, $P_M$, and $F_M$. Before RTL coding and SMT test construction, DeRTL parses the JSON contracts into representation-specific IRs and applies a Python static checker (Fig.~\ref{fig:verification}(a)) to validate each contract IR:
\begin{itemize}
  \item \emph{Structural IR ($S_M$):} checks port/net/instance uniqueness, single-driver complete connectivity (no floating or multi-driven nets), port direction and type/width compatibility, child parameter bindings, and hierarchy acyclicity.
  \item \emph{Protocol IR ($P_M$):} validates sampling edges, channel accept/cancel predicates and payload/hold fields, transaction channel references and monotonic latency bounds, and obligation ownership, cycle delay, and capture scoping.
  \item \emph{Functional IR ($F_M$):} checks acyclic single-assignment combinational rules, output coverage and valid reset rules, operand declarations and width/signedness consistency, and unambiguous priority across competing transition rules.
\end{itemize}

Beyond per-contract checks, the linter verifies cross-contract consistency along the shared-identifier links in Fig.~\ref{fig:rtl_generation}(b): it resolves port, clock, and signal identifiers referenced by $P_M$ and $F_M$ against $S_M$, resolves protocol-event identifiers in $F_M$ against $P_M$, prevents dual-driven or undriven outputs across $S_M$ connections and $F_M$ output rules, and ensures that environment-owned obligations constrain only module inputs for sound SMT encoding in Eq.~\eqref{eq:query}.

To avoid unbounded retry loops, DeRTL enforces a uniform single-attempt budget at each static gate. If contract-side linting detects violations, DeRTL returns structured diagnostics for at most one shared contract revision before freezing the contracts (without consuming the RTL repair budget). After RTL generation, each candidate passes a pre-simulation compilation and static lint gate (Fig.~\ref{fig:verification}(b)) checking Verilog syntax/elaboration and static interface conformance against validated structural and protocol interfaces, with at most one static repair attempt before dynamic simulation.

\subsection{SMT-Based Test Generation}
\label{sec:smt-tests}

\begin{figure}[h]
    \centering
    \includegraphics[width=\linewidth]{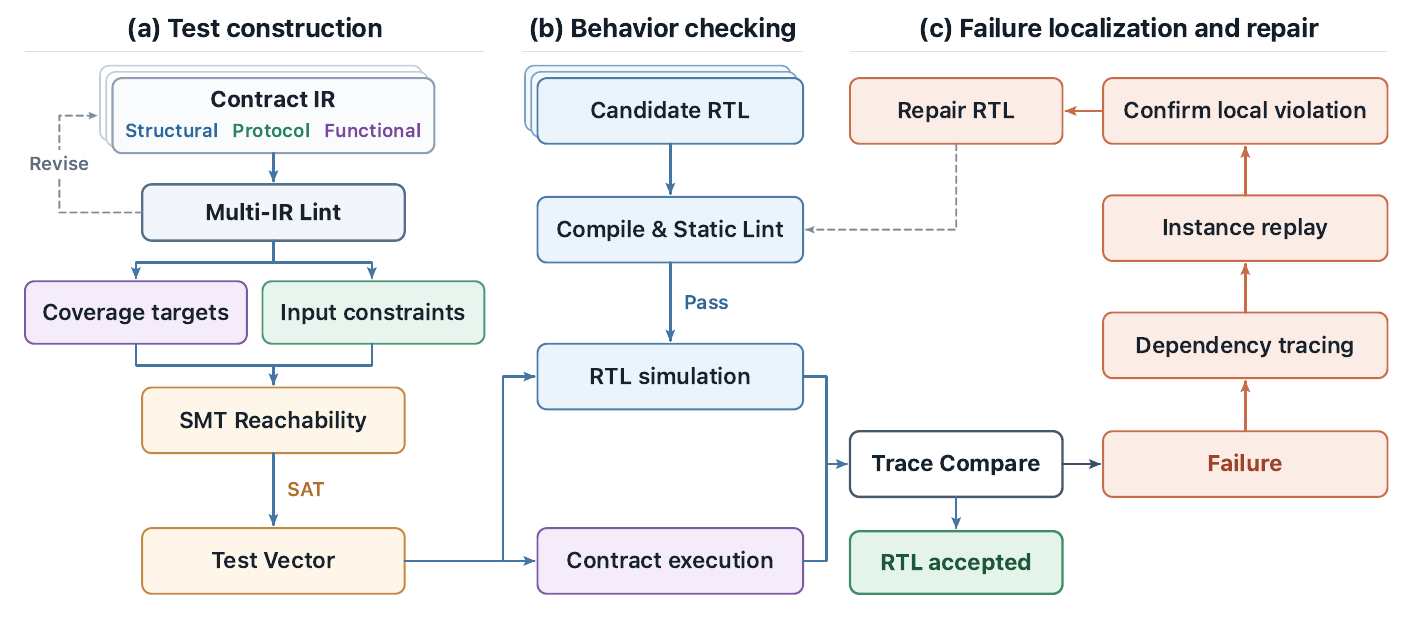}
    \caption{Multi-IR static linting, SMT-based test construction, and hierarchical verification and repair with the executable contract intermediate representation (IR).}
    \label{fig:verification}
\end{figure}

As shown in Fig.~\ref{fig:verification}(a), once the contract IRs of $S_M$, $P_M$, and $F_M$ pass multi-IR static linting, DeRTL lowers them into an executable word-level transition system that models input acceptance, outputs, and state updates. It extracts coverage targets from the IR's state-update rules and output branches. Each target $g$ is a Boolean condition on the current state and inputs.

DeRTL uses bounded model checking to find an input sequence that reaches $g$ within a bound of $B$ cycles while satisfying the environment's protocol obligations. It sends the following query to an SMT solver:
\begin{equation}
  \Phi_{g,B} = I \wedge T_{\mathrm{IR}}^{(B)} \wedge A_{P,\mathrm{ext}}^{(B)} \wedge G_g^{(B)}.
  \label{eq:query}
\end{equation}
Here, $I$ fixes the initial state, including reset;
$T_{\mathrm{IR}}^{(B)}$ unrolls the IR transitions over $B$ cycles;
$A_{P,\mathrm{ext}}^{(B)}$ encodes the validated external input obligations for every cycle; and
$G_g^{(B)}$ requires $g$ to hold in at least one of the $B$ cycles.

A satisfying assignment yields the input sequence used as the test vector for $g$. DeRTL checks each generated sequence by executing the IR and then applies the same test vector to RTL simulation. It compares RTL and IR outputs at the observation cycles specified by $P_M$. An output mismatch reveals a behavioral discrepancy, but it does not by itself establish which module or connection caused it.

\subsection{IR-Based Verification and Repair}
\label{sec:verification}

An output mismatch may arise from a child module's behavior or from the parent's input drivers, connections, or output logic. To distinguish these cases, DeRTL traces dependencies and replays recorded inputs at instance boundaries (Fig.~\ref{fig:verification}(c)).

Algorithm~\ref{alg:locate} starts at the earliest mismatched output and cycle. DeRTL traces data, control, and register-update dependencies upstream without revisiting the same signal--cycle pair within an instance. When the trace reaches output $y$ of child instance $i$ at cycle $t$, DeRTL replays the complete input history $H_i$ recorded at $i$ on both its RTL $R_i$ and its contract IR $\mathcal{I}_i$. If the values of $y$ still differ at $t$, DeRTL continues tracing inside $i$. If they match, it resumes tracing in the parent.

DeRTL returns $\bot$ if replay is inconclusive or no fault owner can be confirmed. Otherwise, it attempts at most one behavioral repair per candidate, modifying only the identified module and keeping the contracts fixed. It then reruns static lint, replays the original failing inputs, and tests the affected instances and the full design for regressions.

\begin{algorithm}[t]
\caption{Recursive fault localization and repair}
\label{alg:locate}
\begin{algorithmic}[1]
\Require candidate RTL $R$, contract IR $\mathcal{I}$, failing traces $\tau$
\Function{Locate}{$x,\tau$}
  \State $b \gets$ \Call{BacktrackDependencies}{$x,\tau$}
  \If{$b$ reaches output $y$ of child $i$ at cycle $t$}
    \State $\tau_i \gets$ \Call{Replay}{$R_i,\mathcal{I}_i,H_i$}
    \State \textbf{if} replay is inconclusive \textbf{then} \Return $\bot$
    \If{$y$ still differs at cycle $t$ in $\tau_i$}
      \State \Return \Call{Locate}{$(y,t),\tau_i$}
    \Else
      \State $p \gets$ \Call{ParentDependency}{$b$}
      \State \Return \Call{Locate}{$p,\tau$}
    \EndIf
  \EndIf
  \State \Return \Call{ConfirmFaultOwner}{$b$}
\EndFunction
\State $x \gets$ earliest mismatched output and cycle in $\tau$
\State $f \gets$ \Call{Locate}{$x,\tau$}
\If{$f \neq \bot$}
  \State $R' \gets$ \Call{RepairOnce}{$R,\mathcal{I},f$}
  \State rerun static lint on $R'$
  \State replay the original failing inputs on $R'$ and $\mathcal{I}$
  \State retest all affected instances and the full design
\EndIf
\end{algorithmic}
\end{algorithm}

%% file: expriments.tex
\section{Experiments}
\label{sec:experiments}

\subsection{Experimental Setup}
We test on RTL generation tasks from CVDP~\cite{cvdp} and multi-module tasks from ChipVerilog~\cite{chipverilog}. For SMT-based test generation, we use Z3~\cite{z3solver} with an unrolling bound of $B=8$ cycles for every coverage target. A target that is unsatisfiable within $B$ cycles is counted as unsolved. We use Icarus Verilog to simulate RTL and a Python interpreter to run the contract IR. On ChipVerilog, we test DeepSeek V4 Pro~\cite{deepseekai2026deepseekv4}, GPT-5.4~\cite{openai_gpt53_2026}, and Claude Opus 4.5~\cite{anthropic_claude_opus_45_2025}. For each LLM, the same model derives the contracts, generates the RTL, and performs the repair.

We generate five RTL candidates per task. For each task, the model first derives three design contracts from the specification. It then generates RTL for one target module and can reuse child modules generated earlier. Each candidate gets at most one behavioral IR-guided repair attempt. If fault localization finds a faulty child module, the repair can change it. Child modules are also repaired in their own tasks.

A candidate counts as correct only if it passes the official harness: the official test harness for CVDP, and task-specific simulation or equivalence checks against the reference design for ChipVerilog. The harness is used only for final evaluation and gives no feedback to the repair step.
The \textit{pass@k} metric is defined as follows:
\begin{equation}
    \text{pass@k} :=
    \mathbb{E}_{\text{Problems}}
    \left[
        1 - \frac{\binom{n-c}{k}}{\binom{n}{k}}
    \right]
\end{equation}
where $n=5$ represents the total number of generated samples, $c$ is the number of candidates passing the official validation flow, and $k \leq 5$ specifies the number of selected samples.

\subsection{IR Coverage and Agreement with Official Evaluation}
\label{sec:ir_quality}

Table~\ref{tab:ir} reports the coverage of the generated tests on the contract IR and the agreement between IR-based acceptance and the official harness on ChipVerilog. The generated tests reach 91.43\% IR branch coverage (at least 90\% on every task) and cover 97.33\% of the coverage targets; the remaining 2.67\% of targets are unsolved. Every task has at least three test sequences (16.7 on average).

To evaluate how reliably IR-based acceptance predicts functional correctness, we treat a candidate accepted by the IR checks as a positive prediction and the official harness outcome as ground truth. IR-based acceptance has a precision of 95.24\%. Conversely, 0.93\% of the candidates that fail the official harness are accepted by the IR checks. These false positives occur mainly when the contract IR and RTL share a specification misinterpretation (e.g., synchronous reset behavior or NaN quiet-bit encoding) or when a mismatch emerges only beyond the $B=8$ cycle bound (e.g., under back-to-back pipeline inputs). IR-based acceptance is therefore a reliable pre-check before final evaluation.

\begin{table}[h]
\centering
\caption{ChipVerilog IR coverage and agreement with the official harness. Precision and false-positive rate (FPR) evaluate IR-based acceptance against official harness outcomes.}
\label{tab:ir}

\small
\renewcommand{\arraystretch}{1.12}
\setlength{\tabcolsep}{6pt}

\begin{tabular}{@{}lc@{}}
\toprule
\textbf{Metric} & \textbf{Average Result} \\
\midrule
IR branch coverage & 91.43\% \\
IR coverage-target reach rate & 97.33\% \\
IR unsolved target rate & 2.67\% \\
Tasks with $\geq 90\%$ IR branch coverage & 100\% \\
Mean test sequences per task & 16.7 \\
\midrule
Precision & 95.24\% \\
FPR & 0.93\% \\
\bottomrule
\end{tabular}
\end{table}

\subsection{Functional Correctness on CVDP}

We use four CVDP categories to evaluate DeRTL on different RTL task types. Table~\ref{tab:cvdp-results} reports pass@1; DeRTL uses GPT-5.4, and results for the other methods are taken from their reported setting.

The full workflow achieves the best result in all four categories. With the same GPT-5.4 backbone, it raises pass@1 over direct generation by 29.79, 54.09, 25.98, and 45.45~pp on code completion, spec-to-RTL, code modification, and component reuse, respectively. Repair improves all four categories, by 8.51, 10.81, 8.86, and 18.18~pp, respectively; the largest gain is on component reuse (59.09\% to 77.27\%). Code modification is the only category in which Generation alone (60.76\%) falls below the best baseline (ACE-RTL Generator, 65.09\%); repair lifts it to 69.62\%. Generation and repair therefore both contribute to the final result.

\begin{table*}[t]
    \caption{Functional pass@1 on CVDP (\%). DeRTL uses GPT-5.4. Bold marks DeRTL Generation + Repair.}
    \label{tab:cvdp-results}
    \centering
    \begin{threeparttable}
        \small
        \renewcommand{\arraystretch}{1.12}
        \begin{tabular*}{\textwidth}{@{\extracolsep{\fill}}lcccc@{}}
            \toprule
            \textbf{Configuration}
                & \shortstack{\textbf{CID002}\\Code completion}
                & \shortstack{\textbf{CID003}\\Spec-to-RTL}
                & \shortstack{\textbf{CID004}\\Code modification}
                & \shortstack{\textbf{CID005}\\Component reuse} \\
            \midrule
            DeepSeek V4 Pro
                & 41.06 & 46.96 & 42.75 & 34.55 \\
            GPT-5.4
                & 36.17 & 42.31 & 43.64 & 31.82 \\
            Gemini 3.1 Pro Preview
                & 53.83 & 64.82 & 65.00 & 55.45 \\
            RTL-Interact~\cite{shi2026rtlinteract}
                & 40.60 & 50.50 & 48.00 & \textemdash \\
            MAGE~\cite{mage}
                & 44.68 & 53.85 & 50.91 & \textemdash \\
            ACE-RTL Generator~\cite{deng2026acertl}
                & 39.57 & 49.74 & 65.09 & \textemdash \\
            \midrule
            Contract-guided generation (GPT-5.4)
                & 57.45 & 85.59 & 60.76 & 59.09 \\
            Contract-guided generation + IR-based repair (GPT-5.4)
                & \textbf{65.96} & \textbf{96.40} & \textbf{69.62} & \textbf{77.27} \\
            \bottomrule
        \end{tabular*}
    \end{threeparttable}
\end{table*}

\begin{table*}[t]
  \centering
  \caption{ChipVerilog functional pass rates (\%). Bold marks the highest overall pass@1 and pass@5.}
  \label{tab:chipverilog-module-results}
  \small
  \setlength{\tabcolsep}{2.8pt}
  \renewcommand{\arraystretch}{1.12}
  \begin{tabular*}{\textwidth}{@{\extracolsep{\fill}}llrrrrrrrr@{}}
    \toprule
    \multirow{2}{*}{Model} &
    \multirow{2}{*}{Method} &
    \multicolumn{2}{c}{\shortstack{1 Module}} &
    \multicolumn{2}{c}{\shortstack{2 Modules}} &
    \multicolumn{2}{c}{\shortstack{3+ Modules}} &
    \multicolumn{2}{c}{\shortstack{Overall}} \\
    \cmidrule(lr){3-4}\cmidrule(lr){5-6}
    \cmidrule(lr){7-8}\cmidrule(l){9-10}
    & & Pass@1 & Pass@5 & Pass@1 & Pass@5
      & Pass@1 & Pass@5 & Pass@1 & Pass@5 \\
    \midrule

    \multirow{4}{*}{DeepSeek V4 Pro}
    & Spec-direct generation
    & 19.46 & 29.73 & 14.00 & 40.00
    & 0.00 & 0.00 & 13.44 & 23.44 \\
    & Spec-direct generation + IR-based repair
    & 30.81 & 43.24 & 36.00 & 60.00
    & 11.76 & 29.41 & 26.56 & 42.19 \\
    & Contract-guided generation
    & 28.11 & 43.24 & 44.00 & 60.00
    & 8.24 & 17.65 & 25.31 & 39.06 \\
    & Contract-guided generation + IR-based repair
    & 45.95 & 56.76 & 46.00 & 70.00
    & 48.24 & 58.82 & 46.56 & 59.38 \\

    \midrule

    \multirow{4}{*}{Claude Opus 4.5}
    & Spec-direct generation
    & 22.16 & 43.24 & 28.00 & 60.00
    & 0.00 & 0.00 & 17.19 & 34.38 \\
    & Spec-direct generation + IR-based repair
    & 29.73 & 59.46 & 40.00 & 70.00
    & 16.47 & 29.41 & 27.81 & 53.13 \\
    & Contract-guided generation
    & 33.51 & 67.57 & 34.00 & 50.00
    & 11.76 & 17.65 & 27.81 & 51.56 \\
    & Contract-guided generation + IR-based repair
    & 41.08 & 67.57 & 44.00 & 70.00
    & 36.47 & 58.82 & 40.31 & \textbf{65.63} \\

    \midrule

    \multirow{4}{*}{GPT-5.4}
    & Spec-direct generation
    & 28.11 & 51.35 & 34.00 & 40.00
    & 0.00 & 0.00 & 21.56 & 35.94 \\
    & Spec-direct generation + IR-based repair
    & 38.38 & 59.46 & 38.00 & 50.00
    & 16.47 & 29.41 & 32.50 & 50.00 \\
    & Contract-guided generation
    & 36.76 & 59.46 & 40.00 & 40.00
    & 10.59 & 17.65 & 30.31 & 45.31 \\
    & Contract-guided generation + IR-based repair
    & 49.19 & 67.57 & 52.00 & 60.00
    & 43.53 & 52.94 & \textbf{48.13} & 62.50 \\

    \bottomrule
  \end{tabular*}
\end{table*}

\subsection{Functional Correctness Across Module Counts}

Table~\ref{tab:chipverilog-module-results} reports pass@1 and pass@5 of the four configurations by module count, which separates the contributions of contract-guided generation and IR-based repair.

Overall, contract-guided generation raises pass@1 over the baseline by 11.87, 8.75, and 10.62~pp for DeepSeek V4 Pro, GPT-5.4, and Claude Opus 4.5, respectively. The full workflow reaches 46.56\%, 48.13\%, and 40.31\% overall pass@1, which is 20.00, 15.63, and 12.50~pp above Baseline + Repair. Because both settings use the same repair method, we attribute the additional gain to contract-guided generation. Generation alone, however, does not outperform Baseline + Repair overall: it is lower in five of the six overall comparisons (pass@1 and pass@5 for each LLM) and equal in the sixth (Claude Opus 4.5, pass@1). The two steps are therefore complementary, and Generation + Repair is the best or tied-best configuration for every LLM, in every group, at both pass@1 and pass@5. Overall pass@5 rises from 23.44\%--35.94\% for the baseline to 59.38\%--65.63\% for the full workflow.

The gains are largest on the 17 tasks with three or more modules (i.e., at least two direct child instance declarations in the reference top module). Here the baseline passes no task for any LLM (0\% pass@1 and pass@5), and Baseline + Repair reaches 29.41\% pass@5. Contract-guided generation alone raises pass@5 to 17.65\%, and adding repair raises it to 52.94\%--58.82\%. On top of contract-guided generation, repair adds 24.71--40.00~pp of pass@1 in this group, compared with 7.57--17.84~pp on single-module tasks, and the full workflow exceeds Baseline + Repair by 20.00--36.48~pp of pass@1. In summary, contract-guided generation and IR-based repair are complementary, and their combined gain is largest on tasks with three or more modules.

\subsection{Repository-Level Evaluation on CVDP Heavy}
\label{sec:cvdp-heavy}

We use \emph{CVDP Heavy}, the repository-context task set introduced in CVDP v1.1.0, to evaluate DeRTL on tasks that require repository navigation and integration reasoning. It is distinct from the original CVDP tasks reported in Table~\ref{tab:cvdp-results}. We use the same 24 public tasks as Trace2Skill~\cite{du2026trace2skill}, six each for spec-to-RTL, code modification, component reuse, and RTL debugging. Across these tasks, the repositories have a median of about 17{,}000 lines of Verilog/SystemVerilog code.

As shown in Table~\ref{tab:cvdp-heavy-baselines}, DeRTL passes 19, compared with 12 for both Claude Code and Codex. It outperforms all three baselines on spec-to-RTL, code modification, and component reuse, and matches Codex on RTL debugging. These results suggest that DeRTL also carries over to repository-level tasks.

\begin{table}[t]
    \caption{Pass counts on the 24 CVDP Heavy tasks used in Trace2Skill's baseline study~\cite{du2026trace2skill}.}
    \label{tab:cvdp-heavy-baselines}
    \centering
    \begin{threeparttable}
        \small
        \renewcommand{\arraystretch}{1.12}
        \setlength{\tabcolsep}{2pt}
        \begin{tabular*}{\columnwidth}{@{\extracolsep{\fill}}llcccc@{}}
            \toprule
            \textbf{CID} & \textbf{Category}
                & \textbf{\shortstack{Trace2Skill\\\cite{du2026trace2skill}}}
                & \textbf{\shortstack{Claude\\Code}}
                & \textbf{Codex}
                & \textbf{\shortstack{DeRTL}} \\
            \midrule
            CID003 & Spec-to-RTL       & 4/6 & 5/6 & 4/6 & 6/6 \\
            CID004 & Code modification & 2/6 & 3/6 & 2/6 & 5/6 \\
            CID005 & Component reuse   & 1/6 & 2/6 & 2/6 & 4/6 \\
            CID016 & RTL debugging     & 2/6 & 2/6 & 4/6 & 4/6 \\
            \midrule
            \textbf{Overall} & \textbf{24 tasks} & \textbf{9/24}
                & \textbf{12/24} & \textbf{12/24} & \textbf{19/24} \\
            \bottomrule
        \end{tabular*}
    \end{threeparttable}
\end{table}

\begin{figure*}[t]
    \centering
    \includegraphics[width=\textwidth]{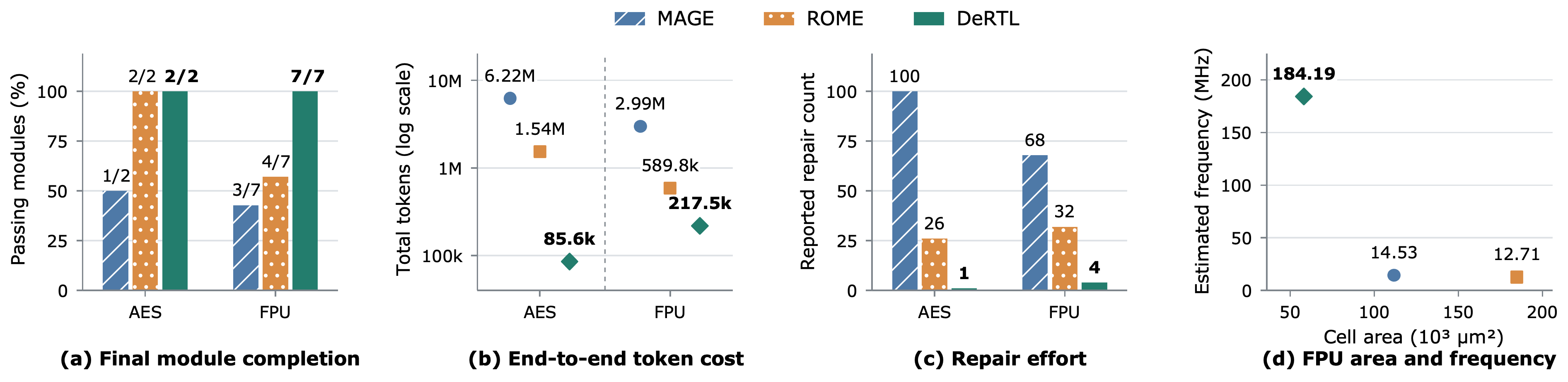}
    \caption{End-to-end results on AES and FPU. (a) Final fraction of passing modules, with labels showing passed/total counts. (b) Measured total tokens on a logarithmic axis. Labels use k for $10^3$ and M for $10^6$ tokens. (c) Reported repair counts. (d) Post-synthesis cell area ($10^3~\mu\mathrm{m}^2$) and OpenSTA-estimated maximum frequency (MHz) of the generated FPU outputs.}
    \label{fig:end-to-end-agents}
\end{figure*}

\subsection{End-to-End Comparison with Agentic RTL Systems}
\label{sec:end-to-end-agents}

We compare DeRTL with two agentic RTL systems, MAGE~\cite{mage} and ROME~\cite{nakkab2024rome}, on AES from RealBench~\cite{jin2025realbench} (two modules) and FPU from ChipVerilog~\cite{chipverilog} (seven modules). MAGE uses separate agents for RTL generation, testbench construction, simulation, and debugging. ROME uses hierarchical prompts to write the submodules and then joins them in the top module. All three systems use GPT-5.4 via the API. We run the official implementations of MAGE and ROME with an iteration limit of 100 for each baseline. DeRTL allows at most one repair attempt per module. Fig.~\ref{fig:end-to-end-agents}(a)--(c) reports the fraction of passing modules, the total tokens, and the repair counts.

On AES, DeRTL and ROME both pass the encryption and decryption modules, whereas MAGE passes only the encryption module. DeRTL uses 85,582 tokens, which is 94.5\% fewer than ROME (1,542,551) and 98.6\% fewer than MAGE (6,219,781), and needs one repair, compared with 26 for ROME and 100 for MAGE.

On FPU, DeRTL passes all seven modules, including the top module, whereas ROME passes four and MAGE passes three. DeRTL uses 217,515 tokens, which is 63.1\% fewer than ROME (589.8k) and 92.7\% fewer than MAGE (2.99M), and needs four repairs, compared with 32 for ROME and 68 for MAGE. DeRTL is thus the only system that completes both designs, and it uses the fewest tokens and repairs on each.

To evaluate implementation quality, we synthesize all FPU implementations using Yosys and ABC with the Nangate45 (45~nm) standard-cell library at the typical corner (1.10~V, 25~$^\circ\mathrm{C}$) and a common mapping delay target of 5~ns. We report the total mapped cell area and estimate the maximum frequency using pre-layout static timing analysis with OpenSTA under a 10~ns reference clock. As shown in Fig.~\ref{fig:end-to-end-agents}(d), DeRTL is the only functionally complete FPU implementation and achieves the smallest mapped cell area with an estimated frequency of 184.19~MHz, compared with 14.53~MHz for MAGE and 12.71~MHz for ROME. These FPU results suggest that specifying interfaces, cycle-level behavior, and state updates before coding can guide the LLM toward RTL implementations with smaller cell area and higher estimated frequency.